\documentclass[
 reprint,
superscriptaddress,
 amsmath,amssymb,
 aps,
]{revtex4-2}

\usepackage{xcolor}
\usepackage{graphicx}
\usepackage{dcolumn}
\usepackage{bm}

\begin{document}

\title{Single-mode vacuum squeezing with an integrated photonic \\ Fabry-Perot Bragg-grating microresonator}%

\author{Ruijian Wang}
\thanks{These authors contributed equally to this work.}
\affiliation{Electrical, Computer \& Energy Engineering, University of Colorado Boulder, Boulder, Colorado 80309, USA.}
\affiliation{Department of Physics, University of Colorado Boulder, Boulder, Colorado 80309, USA.}

\author{Yang Zhang}
\thanks{These authors contributed equally to this work.}
\affiliation{Department of Electrical and Computer Engineering, University of Maryland, College Park, MD 20770, USA.}

\author{Chengdao Yu}
\affiliation{Department of Electrical and Computer Engineering, University of Maryland, College Park, MD 20770, USA.}

\author{Masoud Heidari Khouzani}
\affiliation{Department of Electrical and Computer Engineering, University of Maryland, College Park, MD 20770, USA.}

\author{Shadrach Sarpong}
\affiliation{Department of Electrical and Computer Engineering, University of Virginia, Charlottesville, Virginia 22904, USA.}

\author{Steven Bowers}
\affiliation{Department of Electrical and Computer Engineering, University of Virginia, Charlottesville, Virginia 22904, USA.}

\author{Olivier Pfister}
\affiliation{Department of Physics, University of Virginia, Charlottesville, Virginia 22904, USA.}
\affiliation{Department of Electrical and Computer Engineering, University of Virginia, Charlottesville, Virginia 22904, USA.}

\author{Xu Yi}
\affiliation{Department of Electrical and Computer Engineering, University of Virginia, Charlottesville, Virginia 22904, USA.}
\affiliation{Department of Physics, University of Virginia, Charlottesville, Virginia 22904, USA.}

\author{Mario Dagenais}
\email{Corresponding author: dage@umd.edu}
\affiliation{Department of Electrical and Computer Engineering, University of Maryland, College Park, MD 20770, USA.}

\author{Scott A. Diddams}
\email{Corresponding author: scott.diddams@colorado.edu}
\affiliation{Electrical, Computer \& Energy Engineering, University of Colorado Boulder, Boulder, Colorado 80309, USA.}
\affiliation{Department of Physics, University of Colorado Boulder, Boulder, Colorado 80309, USA.}

\date{\today}

\begin{abstract}

Photonic integrated circuits open new opportunities to use the Kerr nonlinearity for generating non-classical states of light in nanophotonic waveguides, addressing impactful applications in quantum computing and metrology. Previous work has exclusively used traveling-wave microring designs to generate and study vacuum and bright quadrature squeezing. 
Instead, we introduce an integrated linear Fabry-Perot microcavity architecture in 300 nm low-loss silicon nitride that has the benefits of bandgap and dispersion engineering with waveguide Bragg-grating mirrors. With such Fabry-Perot Bragg grating (FPBG) cavities we demonstrate single-mode quadrature squeezing of $0.61\pm 0.10$ dB, and further show 19 dB of variance in the anti-squeezed quadrature. The design flexibility of the FPBG offers new approaches to minimize nonlinear parasitic loss channels and engineer the cavity escape efficiency, thereby broadening the range of nonlinear integrated circuits for quantum photonic applications.

\end{abstract}

\maketitle



\noindent \textbf{Introduction: }Squeezed light with quadrature noise below the shot-noise limit, is a key resource for quantum sensing, precision metrology, and quantum information processing~\cite{caves1981quantum,polzik1992spectroscopy,lloyd1999cv,taylor2016quantum,lawrie2019quantum}.
Historically, work on optical squeezing has primarily employed experiments built with discrete bulk optical components. Indeed, the first measurements of squeezed light employed $\chi^{(3)}$ four-wave mixing (FWM) \cite{slusher1985observation} and $\chi^{(2)}$ based optical parametric amplification~\cite{wu1986generation} with laser beams propagating between nonlinear elements in free-space. These approaches have been significantly refined, leading to measurements of squeezing as large as 15 dB \cite{vahlbruch2016detection} in the context of efforts to enhance the sensitivity of interferometers used to detect gravitational waves~\cite{caves1981quantum,LIGO2019quantum}. Important parallel efforts are developing squeezed states of light for photonic quantum computing~\cite{braunstein2005CVquantum,menicucci2006cvuniversal} and quantum information processing~\cite{chen2014experimental,zhong2020quantum}.

Photonic integrated circuits (PICs) provide a powerful new platform for squeezed light generation and application~\cite{clark2026integratedCVquantum,dean2026practical,avik2015,Xanadu2020ScienceAdvances,Gaeta2020prl,Xanadu2021NatComm, xuyi2021squeezed, Rajveer2022science, herr2025NatComm, dutt2025highly,zheshen2026squeezed,mengjieyu202618}. Tight spatial confinement of light in nanophotonic structures can be combined with geometric dispersion engineering to realize efficient nonlinear interactions in material platforms with either $\chi^{(2)}$ or $\chi^{(3)}$ nonlinearities~\cite{Gaeta2019NatPho,LN2023Science}. A wide design space of low-loss materials, cavity configurations, integrated filters and interferometers is complemented by heterogeneously integrated laser sources, modulators, detectors and CMOS electronics~\cite{Xu2026heterogeneously,Ferranti2026generation,Andreas2026heterogeneously,shekhar_roadmapping_2024,wan_integrating_2026}. This opens the possibility for very compact, stable, and ultimately inexpensive, integrated circuitry and devices for a wide range of quantum metrology and computation~\cite{xanadu2025integrated,moody_2022_roadmap,PsiQuantum_2025_Nature,clark2026integratedCVquantum}.

\begin{figure*}[t]
    \centering
    \includegraphics[width=\textwidth]{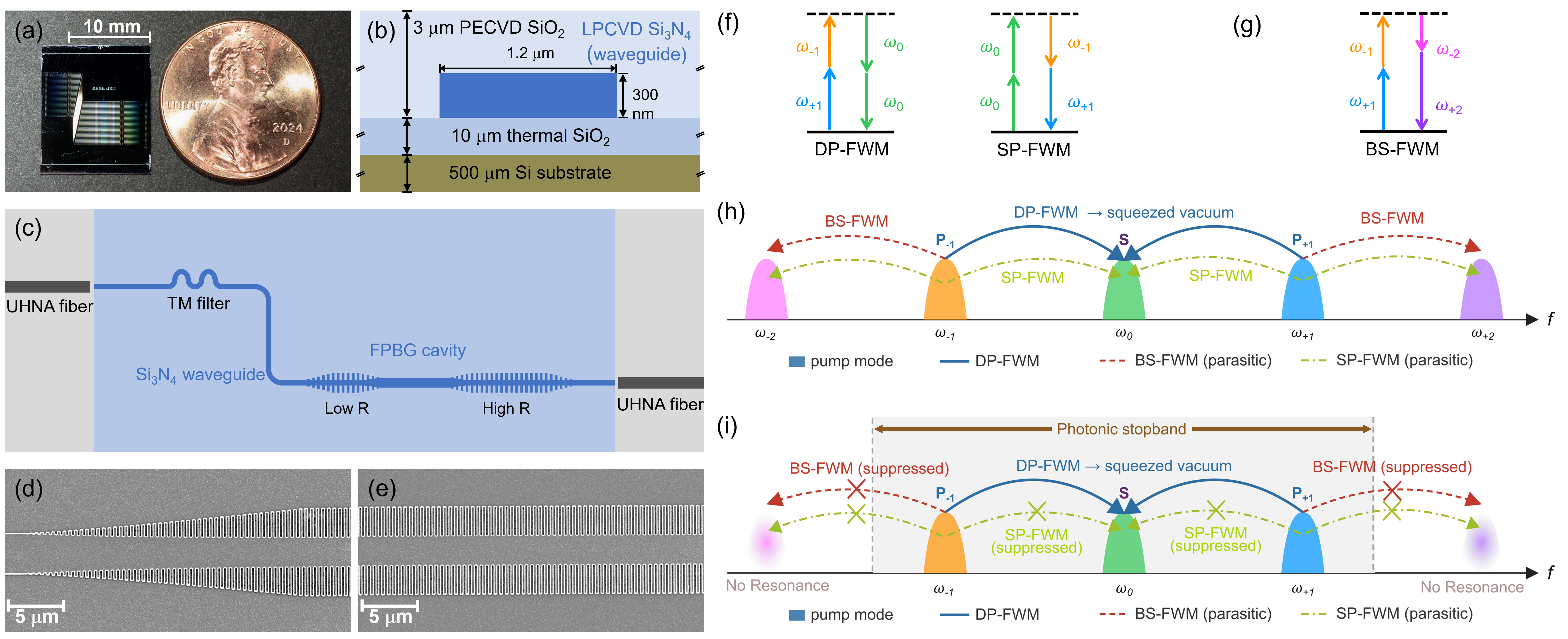} 
    \caption{\label{fig:conceptfwm} Fabry-Perot Bragg Grating (FPBG) cavity layout and four wave mixing (FWM) for squeezed vacuum generation. (a) A photo of the FPBG chip used for squeezing measurement. (b) An end view of the FPBG squeezer chip. The routing waveguide is an oxide-clad SiN waveguide with a cross section of $300~$nm in height and $1.2~{\rm \mu m}$ in width, and the FPBG has the intracavity waveguide width of $3.432~\mu$m. (c) Top view of the squeezer chip and fiber coupling. Light is coupled into the left side of the chip using ultra-high numerical aperture (UHNA) fiber with index matching fluid. The buried SiN waveguide contains an integrated filter to block any residual TM mode before coupling the TE pump mode to the FPBG cavity with tapered gratings that have varying width.  
    The BGs have a different number of pairs of fingers that modulate the waveguide width in the input and output directions. In practice 200 (input) and 600 (output) pairs are used to give a much higher reflectivity on the output side than the input. 
    (d) SEM image of the tapered grating, and (e) periodic high reflector. (f) Energy diagrams showing important case of degenerate four-wave mixing (FWM). One can use dual-pump (DP-FWM) to generate single-mode squeezing~\cite{Xanadu2021NatComm}, or use single-pump (SP-FWM) to generate two-mode squeezing~\cite{zheshen2026squeezed}. (g) Fully non-degenerate four-wave mixing (FWM) is classified as Bragg scattering FWM (BS-FWM) which functions as a parasitic loss mechanism in the dual-pump scheme.  (h) FWM in a 5-mode cavity. (i) FWM in an ideal 3-mode cavity with stopband. In both (h) and (i), the cavity modes are equally spaced, such that by aligning the frequency of the phase-coherent dual pumps $P_{-1}$ and $ P_{+1} $ to the cavity resonance modes $\omega_{-1}$ and $\omega_{+1}$, squeezing at $\omega_0$ is generated. Energy conservation requires that  $\omega_{P_{-1}}+\omega_{P_{+1}} = 2 \times \omega_0$ .}
\end{figure*}

The past decade has seen significant effort aimed at developing and maturing integrated photonic squeezed light hardware. For squeezing experiments that utilize the $\chi^{(2)}$ nonlinearity, most recent work has employed thin-film lithium niobate~\cite{furst2011WGMniobate} with periodic poling~\cite{PPLN2011efficient,Rajveer2022science,mengjieyu202618}. With the $\chi^{(3)}$ nonlinearity, squeezing in microresonators fabricated from low-loss silicon nitride and silica have both been demonstrated. In the silicon nitride (SiN) platform, there have been efforts for both two-mode squeezing~\cite{avik2015,xuyi2021squeezed,Gaeta2020prl,dutt2025highly,zheshen2026squeezed}, in which a single pump generates correlated pairs of photons with different frequencies, and single-mode squeezing~\cite{xanadu2025integrated,herr2025NatComm}, where two pumps created correlated photons at the same frequency. Here, a key challenge is suppressing parasitic four-wave-mixing (FWM) processes, such that only the desired mode pair is phase matched~\cite{Gaeta2020prl}. Prior squeezing work has accomplished this with coupled microrings ~\cite{Xanadu2021NatComm,xanadu2025integrated} or tailored nano-corrugations~\cite{herr2025NatComm} in the resonator to hybridize and detune selected unwanted resonances.

In this work, we introduce a SiN integrated photonic Fabry-Perot Bragg grating (FPBG) cavity for squeezing with suppression of parasitic FWM processes. The strong Bragg-grating dispersion dominates the waveguide dispersion\cite{mario2020acs} and reshapes the cavity-mode spectrum, naturally favoring a single phase-matched mode pair. We leverage this advantage to demonstrate single-mode squeezing (SMS) with 0.61 $\pm$ 0.10 dB noise reduction, with known loss mechanisms limiting the measured squeezing. Our modeling predicts that usable off-chip squeezing of $>10$ dB should be achievable with realistic devices that minimize loss and optimize escape efficiency. 
Beyond single mode squeezed vacuum generation, similar devices can be used for bright squeezed (intensity difference squeezed) state twin-beam sensing applications. 



\noindent \textbf{Concept \&  Device Design: } The FPBG cavities and the physical concepts underpinning our squeezing experiments are shown in Fig.~\ref{fig:conceptfwm}. The cavities and their advanced tapered gratings were fabricated in 300-nm-thick SiN. Device images and the fabrication structure are shown in Fig.~\ref{fig:conceptfwm}(a)-(e), with more details provided in Ref.~\cite{mario2025ol} and the Methods section. 

Fig.~\ref{fig:conceptfwm}(f)-(i) illustrate the four-wave mixing (FWM) that drives the squeezing, as well as the way the Bragg grating stopband is engineered to favor specific nonlinear pathways.  For single-mode squeezing with FWM in an equally spaced cavity model, we use dual-pump-FWM (DP-FWM) in which two pumps at frequencies $\omega_{-1}$ and $\omega_{+1}$ generate photon pairs at $\omega_0$.  Energy is conserved, such that $\omega_0=(\omega_{-1}+\omega_{+1})/2$. The inverse process of single-pump FWM (SP-FWM) has a pump at $\omega_0$ to yield two-mode squeezing with photon pairs at $\omega_{-1}$ and $\omega_{+1}$. These processes can be enhanced by using a resonator such that all frequencies are aligned with three cavity modes. However, for the case of DP-FWM, both SP-FWM and the non-degenerate Bragg-scattering FWM (BS-FWM) can act as effective loss mechanisms that reduce the amount of squeezing at frequency $\omega_0$, as shown in Fig.~\ref{fig:conceptfwm}(h).  To overcome this, a nanophotonic FPBG resonator is constructed to form a narrow photonic stopband that suppresses these parasitic processes.  This is shown in Fig.~\ref{fig:conceptfwm}(i).

Within the stopband, the gratings provide wavelength-selective feedback with a strongly wavelength-dependent reflection phase. The resonant modes of the cavity satisfy the round-trip phase condition:
\begin{equation}
    2\beta(\lambda)\,L + \varphi_\mathrm{BG}(\lambda) = 2\pi m,
    \label{eq:roundtrip}
\end{equation}
where $\beta(\lambda)$ is the propagation constant of the cavity waveguide, $m$ is the longitudinal mode order, and $L$ is the physical cavity length. The total round-trip phase accumulated from both Bragg mirrors is $\varphi_\mathrm{BG}(\lambda)$, which varies strongly with wavelength through the grating penetration depth. This reflective phase dispersion dominates over the material and waveguide dispersion and is the primary cause for variation of the cavity free spectral range, $FSR\approx c/(2n_{eff}L$), across the stopband, where $n_{eff}$ is the effective refractive index of the waveguide mode.

\begin{figure*} 
    \centering
    \includegraphics[width=\textwidth]{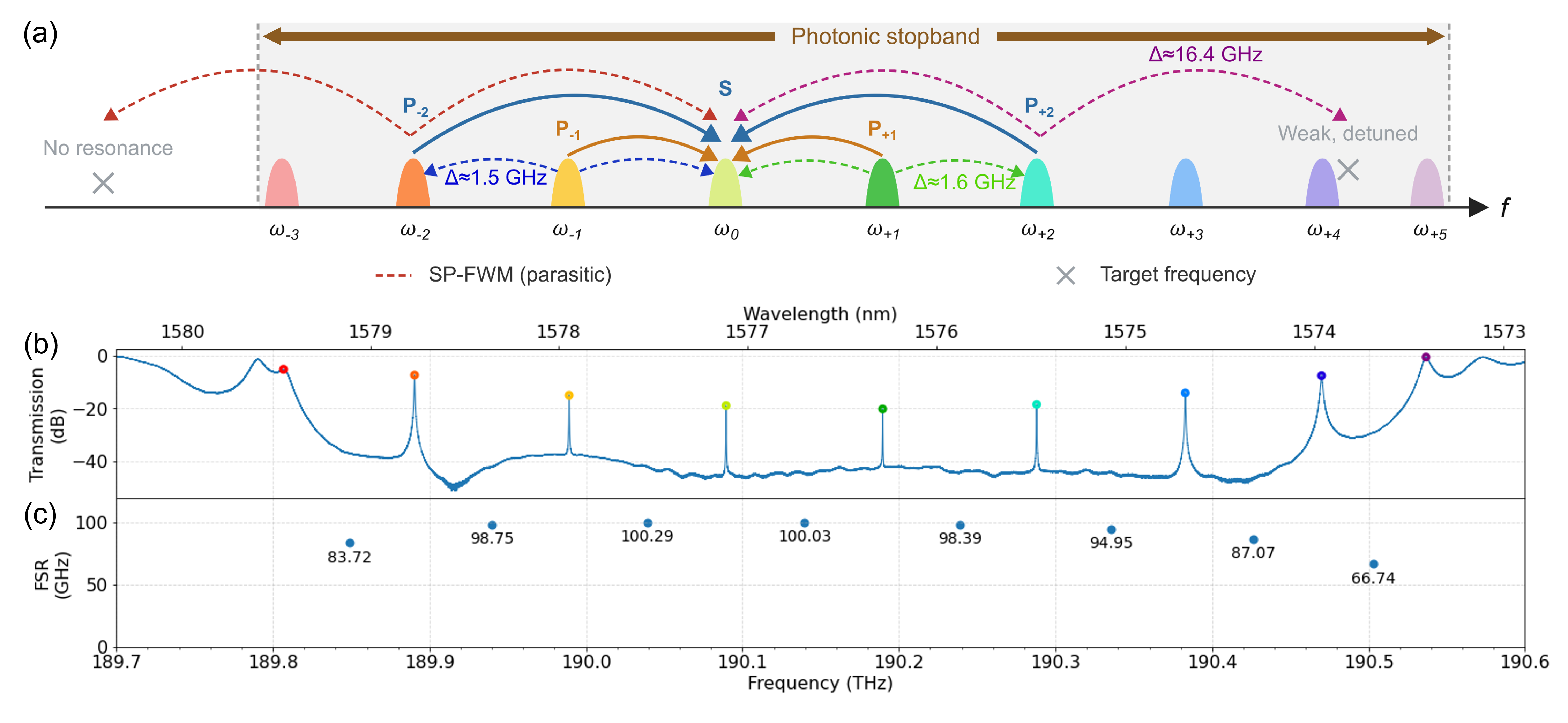}
    \caption{\label{fig:concept}Phase-matching selectivity for squeezing measurement from a FPBG cavity with 7 resonance modes inside the stopband. (a) FWM processes among the various modes in the cavity. We define the squeezing mode as mode 0. When pumping at the $\pm~1$ mode pair, SP-FWM contributes strongly for generating photons at mode 0, and leads to excess noise. Instead, by pumping at $\pm~2$ modes, the SP-FWM and BS-FWM can be efficiently suppressed, since the $-4$ mode is outside the stopband. In this situation squeezing was observed. (b) The transmission spectrum of the squeezer device for this work, as measured by sweeping the CW laser across the stopband. The resonant modes are indicated by the colored dots. (c) The corresponding measured FSRs, as determined by the difference of the optical frequencies of the two adjacent modes. Here the blue dots are positioned between the two respective modes.}
\end{figure*}

To connect this picture to the standard cavity input-output formalism, the FPBG is modeled as a Fabry-Perot cavity with two mirrors of power reflectivities $R_1$ (front, low-$R$) and $R_2$ (back, high-$R$), both with transmittances much less than unity. In the high-reflectivity limit, the external coupling rates are
\begin{equation}
    \kappa_{\mathrm{ext},1} \approx \mathrm{FSR} \times T_1, \qquad
    \kappa_{\mathrm{ext},2} \approx \mathrm{FSR} \times T_2,
    \label{eq:kext}
\end{equation}
where $T_i = 1 - R_i$ are the mirror power transmittances. The cavity field equation is then formally equivalent to that of a ring resonator with a drop port, enabling direct use of the standard cavity squeezing theory.

Maximizing escape efficiency $\eta_\mathrm{esc}$ is critical, as the total detected squeezing scales as $\eta_\mathrm{tot} = \eta_\mathrm{esc} \cdot \eta_\mathrm{sys}$, where $\eta_\mathrm{sys}$ encompasses all downstream losses from the chip facet to the photodetectors. We write the total (loaded) energy decay rate of the cavity mode as
$\kappa_L = \kappa_\mathrm{ext,1} + \kappa_\mathrm{ext,2} + \kappa_0$, where $\kappa_0$ is the intrinsic loss rate, that is the sum of all channels that remove a photon from the cavity mode without delivering it to an output port: waveguide propagation loss, scattering in the corrugated grating sections, residual mode-conversion loss at the tapered grating transitions, and substrate leakage. Since the squeezed vacuum is collected only through the front mirror, the escape efficiency is
\begin{equation}
\eta_\mathrm{esc}=\frac{\kappa_\mathrm{ext,1}}
{\kappa_\mathrm{ext,1}+\kappa_\mathrm{ext,2}+\kappa_0}
=\frac{\kappa_\mathrm{ext,1}}{\kappa_L},
\end{equation}
and $\kappa_\mathrm{ext,2}$, like $\kappa_0$, acts as a loss channel. To maximize $\eta_\mathrm{esc}$ the device is strongly overcoupled through the front mirror: $R_1$ is reduced while $R_2\rightarrow1$.

The squeezer device is one of the waveguides from the chip shown in Fig. \ref{fig:conceptfwm}(a). It has a measured loaded quality factor $Q_L\approx2.35\times10^{6}$ at $\lambda_0=1576.8$~nm and $\mathrm{FSR}\approx100$~GHz, corresponding to a loaded linewidth
$\kappa_L/2\pi=\nu_0/Q_L\approx81$~MHz. With the asymmetric mirror design, 200 grating periods at the front and 600 at the back, the back mirror is effectively perfectly reflecting and $\kappa_\mathrm{ext,2}$ can be neglected, so that $\eta_\mathrm{esc}\simeq\kappa_\mathrm{ext,1}/ (\kappa_\mathrm{ext,1}+\kappa_0)$.

Evaluating this expression requires measuring $\kappa_\mathrm{ext,1}$ and $\kappa_0$ separately, whereas a linewidth measurement determines only their sum. Of the channels contributing to $\kappa_0$, only the waveguide propagation loss is accessible from a straight-waveguide measurement; the
loss associated with the corrugated grating sections and the tapered transitions is not, and in a strongly overcoupled cavity of high finesse these contributions are small enough in absolute terms, yet influential enough on $\kappa_0$, that they cannot be neglected. The intrinsic
quality factor of this device therefore cannot be extracted accurately from the present data, and we do not evaluate Eq.~(3) here, quoting instead the escape efficiency measured directly as described below. An accurate determination of $\kappa_0$ requires a dedicated measurement,
for example a series of cavities of varying mirror reflectivity or cavity length, from which $\kappa_0$ is obtained as the zero-coupling intercept, or a calibrated two-port reflection and transmission fit.



The stopband of the device used in our measurements differs from the ideal case described in Fig.~\ref{fig:conceptfwm}(i) and its measured details are shown in Fig.~\ref{fig:concept}. For the dual-pump squeezing scheme, two pump modes at $\omega_{p1} = \omega_0 - N \cdot \mathrm{FSR}$ and $\omega_{p2} = \omega_0 + N \cdot \mathrm{FSR}$ are symmetrically placed about the selected center frequency $\omega_0$, where $N$ is the pump mode offset. Energy conservation $\omega_{p1} + \omega_{p2} = 2 \times \omega_s$ is automatically satisfied at $\omega_s = \omega_0$. However, pumps and signal must each land on a cavity resonance, requiring the FSR at the pump modes to equal the FSR at the signal mode --- a condition that generally holds only for a small number of mode pairs in the presence of cavity dispersion.

The FPBG grating dispersion produces FSR values that vary considerably across the 6.5 nm stopband of the squeezer device. By passively selecting the cavity length across a set of fabricated devices, we identify a configuration in which the phase-matching condition is satisfied for the $N = 2$ pump mode pair (pumps at $\pm 2\,\mathrm{FSR}$ from center) but not for $N = 1$. This suppresses parasitic FWM, as shown in Fig.~\ref{fig:concept}(a). In this way, the $+~4$ mode is weak and detuned, while the $-~4$ mode lies outside the stopband and is not resonant.




\begin{figure*}
    \centering
    \includegraphics[width=\textwidth]{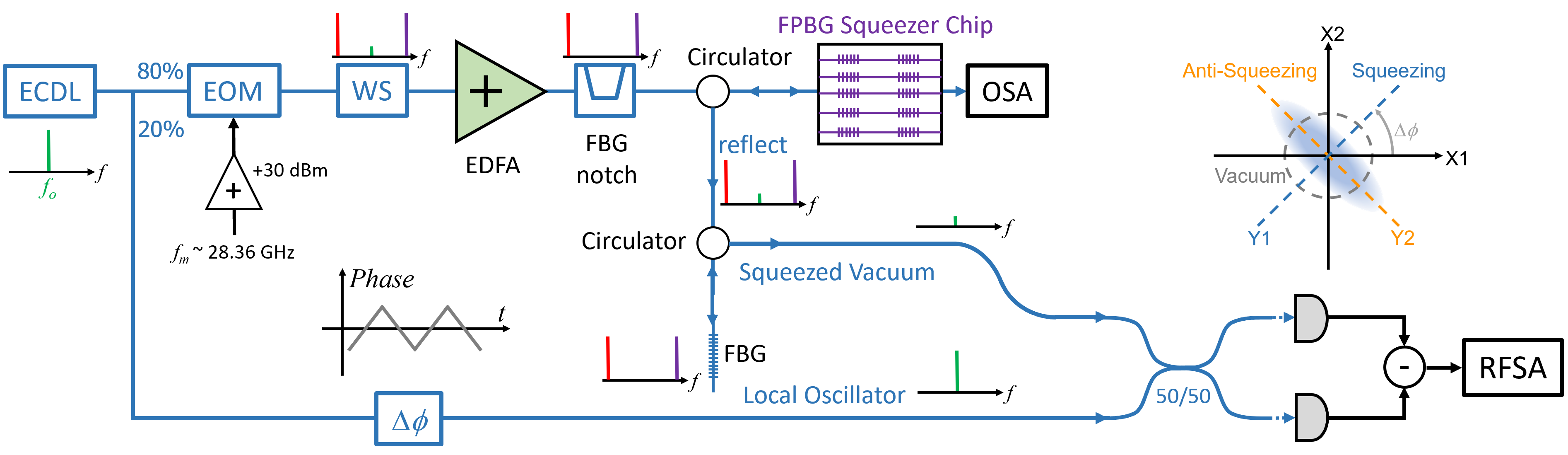}
    \caption{\label{fig:setup}Simplified schematic of our single mode squeezing measurement setup. The optical path length in both arms of the interferometer is balanced to within 1.8~cm (out of approximately 140~m). 
    ECDL: External cavity diode laser; EOM: Electro-optic modulator; EDFA: Erbium-doped fiber amplifier; FBG: Fiber Bragg grating; $\Delta \phi$: Piezo-electric fiber stretcher; RFSA: RF spectrum analyzer. The right top phase space diagram shows squeezed vacuum states with given $X1$, $X2$ quadrature parameters.   By varying the LO phase $\Delta\phi$ with the fiber stretcher shown in the diagram, we can measure the noise power variance.  }
\end{figure*}

\textbf{Experiment \& Results: }Fig.~\ref{fig:setup} shows a simplified schematic of the setup used to demonstrate single-mode squeezed vacuum. Starting from a tunable continuous-wave (CW) laser source at $f_0$, we split the light into two paths: the upper path where squeezed-vacuum (SV) is generated, and  the lower local oscillator (LO) path. In the SV path, we use an electro-optic phase modulator (EOM) to generate a comb of mutually coherent modulation sidebands separated by 28.36 GHz. A programmable amplitude filter selects the $\pm7$th pair to give two pump modes separated by $\sim 397$ GHz.  An erbium-doped fiber amplifier (EDFA) boosts the power of this mode pair to $\sim100$ mW, and a tunable notch filter further suppresses any residual light or ASE at the center frequency $f_0$. As already described, the FPBG cavity is designed such that the generated squeezed vacuum photons primarily escape from the lower reflectivity input port of the cavity. Circulators and a tunable fiber Bragg grating (FBG) are employed to collect light at $f_0$ and filter out the residual pump. In the LO path, we employ a piezo-electric fiber stretcher to modulate the LO phase periodically. As shown by the phase-space diagram in the upper right of  Fig.~\ref{fig:setup}, we set the measurement axis to be $X1$ or $X2$, defined by the LO. The relative phase between the LO and the SV periodically sweeps, giving the projection of squeezing or anti-squeezing quadrature onto the measurement axis. To experimentally realize this we use balanced homodyne detection (BHD).  We combine LO and SV path with a 50:50 fiber beam splitter, the outputs of which are detected by a photodiode pair (95\% quantum efficiency) followed by an integrated low noise transimpedance amplifier (TIA)\cite{Sarpong:26},


\begin{figure}[h]
    \includegraphics[width=\columnwidth]{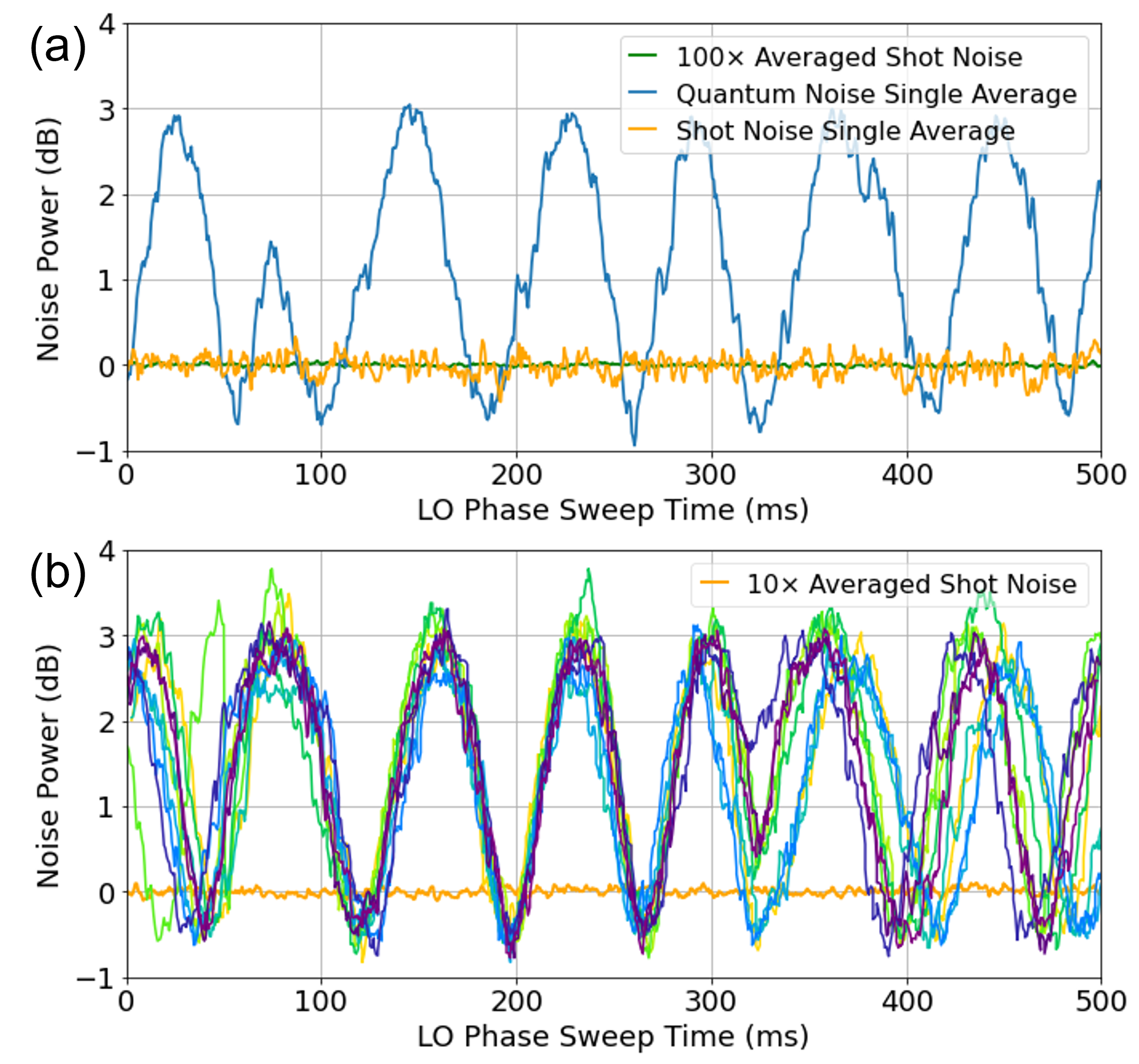} 
    \caption{\label{fig:sqzv1} Measured raw squeezing traces. The LO is triggered by the phase sweep (a) Single measurement of the quantum noise showing as much as 0.9 dB squeezing. A single trace of the shot noise, and 100x averaged shot noise traces are also shown for reference. (b) An ensemble of ten single quantum noise traces, with 10x averaged shot noise trace. By phase aligning and averaging the single traces, 0.61 $\pm$ 0.10 dB squeezing is confirmed.  In (a) and (b), the reference of 0 dB shot noise power is normalized to -76.7 dBm in 100 kHz RBW; the RFSA was set to zero-span at a center frequency of 5 MHz, with 10 Hz VBW.}
\end{figure}

With the radio frequency spectrum analyzer (RFSA) set to zero-span at a center frequency of 5 MHz (RBW = 100 kHz, VBW = 10 Hz), we observe sinusoidal variation of the noise power spectrum. When the phase sweep crosses the in-phase (squeezing) quadrature, the noise power is lower than the shot noise power, which is determined by fully blocking the SV path. Fig.~\ref{fig:sqzv1} (a) shows the quantum noise recorded in a single phase sweep, and compares it to a single trace of the shot noise under the same conditions. Here, we periodically observe up to 0.9 dB quantum noise reduction. Uncontrolled phase fluctuations from the long fiber path of the interferometer introduce variations in the observed squeezing. To illustrate these variations and quantify the statistical significance of the squeezing measurement we present the result of 10 phase sweeps in Fig.~\ref{fig:sqzv1}(b). By aligning the phase across the sweeps and averaging, we obtain an average of 0.61 $\pm$ 0.10 dB squeezing with respect to 0.04 dB of shot noise RMS. The on-chip pump power was set to be $\sim 30$ mW, where we observed $\sim 3$ dB anti-squeezing.

\begin{figure}[h]
    \includegraphics[width=\columnwidth]{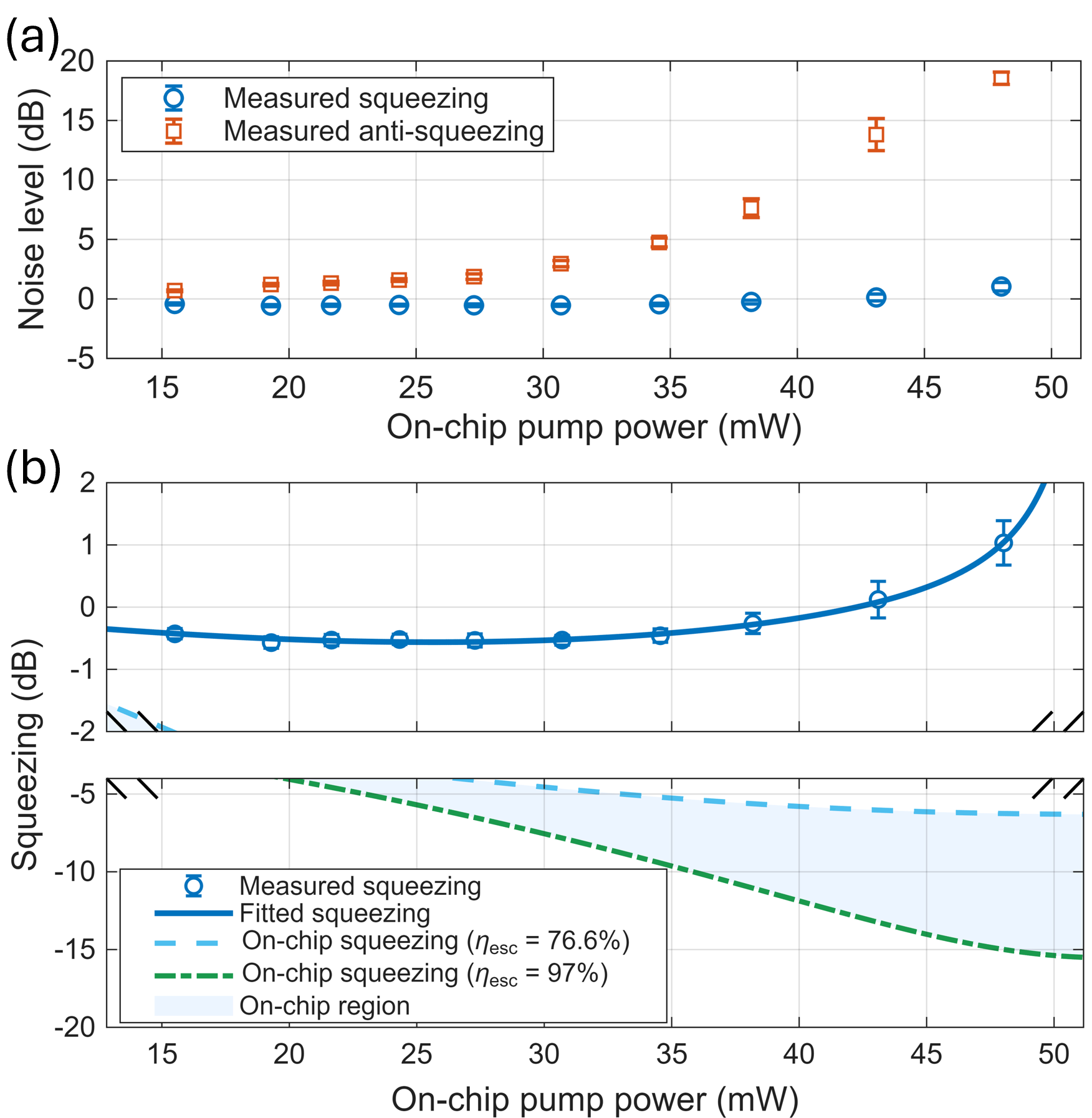} 
    \caption{\label{fig:sqzv2} (a) Measured anti-squeezing and squeezing as a function of on-chip pump power. (b) Fitted and inferred on-chip squeezing as a function of on-chip pump power. The 76.6\% $\eta_\mathrm{esc}$ is fitted with the same squeezer, and the 97\% $\eta_\mathrm{esc}$ is measured from a different waveguide on the same chip.  The blue region is achievable by further escape efficiency engineering.}
\end{figure}

These measurements are repeated at a range of optical powers to yield Fig.~\ref{fig:sqzv2}(a), which shows the measured squeezing and anti-squeezing noise levels as a function of on-chip pump power. Both quantities evolve in the expected manner for sub-threshold parametric amplification: as the pump power increases toward the OPO threshold, the anti-squeezing grows monotonically while the measured squeezing deepens only modestly and begins to saturate. This saturation is characteristic of a system in which optical loss and excess phase noise set a floor on the detectable noise reduction, even as the intracavity parametric gain increases. The asymmetry between the two curves --- the anti-squeezing growing far more steeply than the squeezing deepens --- is a direct signature of phase noise in the measurement chain. In an ideal lossless system the two quadratures would deviate symmetrically from shot noise on a logarithmic scale. 

The data in Fig.~\ref{fig:sqzv2}(a) are consistent with a total efficiency $\eta_\mathrm{tot}$ and are summarized Table~\ref{tab:loss}. Here, we define the total loss from squeezed light generation to detection as: $\eta_\mathrm{tot} = \eta_\mathrm{esc} \cdot \eta_\mathrm{sys}$. Our experimental measurements set $\eta _{sys}$ = -5.57 dB $\pm$ 0.2 dB. The $\eta _{esc}$, however, is hard to calibrate at different pumping conditions. 

The solid curves in Fig.~\ref{fig:sqzv2}(b) are a joint fit of both quadratures to a standard sub-threshold parametric-oscillator model, in which a single-mode squeezed vacuum is degraded by the total detection efficiency $\eta_\mathrm{tot}$ and by a residual, pump-power-dependent phase deviation between the local oscillator and the squeezed vacuum. Normalized to the shot-noise level, the measured variances of the squeezed and anti-squeezed quadratures are
\begin{align}
V_{\mathrm{mea},-}&=\eta_\mathrm{tot}\left(e^{-2r}\cos^{2}\phi
+e^{+2r}\sin^{2}\phi\right)+\left(1-\eta_\mathrm{tot}\right),
\label{eq:Vmeam}\\
V_{\mathrm{mea},+}&=\eta_\mathrm{tot}\left(e^{+2r}\cos^{2}\phi
+e^{-2r}\sin^{2}\phi\right)+\left(1-\eta_\mathrm{tot}\right),
\label{eq:Vmeap}
\end{align}
where $r$ is the squeezing parameter of the field generated in the cavity and $\phi$ is the effective phase deviation in the detection. The factors $e^{\mp2r}$ are the ideal quadrature variances in the absence of loss and phase noise; $r$ grows with on-chip pump power and diverges as the pump approaches threshold. The term $1-\eta_\mathrm{tot}$ is the vacuum noise admitted by the optical loss, and sets a floor $10\log_{10}(1-\eta_\mathrm{tot})$ on the observable noise reduction that no amount of parametric gain can overcome. A nonzero $\phi$ mixes the anti-squeezed quadrature into the measurement, and because $e^{+2r}$ diverges at threshold while $e^{-2r}$ saturates, this contribution grows more rapidly with pump power than the squeezing deepens. 

\begin{table}[!t]
\caption{\label{tab:loss} Measured loss budget.}
\begin{ruledtabular}
\begin{tabular}{cc}

System Element  & Loss (dB) \\ \hline

Escape efficiency, $\eta_{esc}$ & 0.12-1.31\footnote{Measured from different resonators on the same chip. 1.31 dB (74.0\%) is measured for the waveguide in which we observed maximum squeezing.} \\ \hline
Chip to fiber coupling &  2.5\footnote{We use UHNA4 fiber and refractive index matching liquid. In some cases we were able to achieve 1.8-1.9 dB loss. However, we measured 2.5 dB for the waveguide where we observed maximum squeezing}\\
In-fiber loss & 2.85$\pm$ 0.2\footnote{Measured from the chip's input coupling fiber until the photodetector, which includes losses from fiber splicing, fiber connections, circulators, FBG filter, polarization control paddles, splitters and power unbalancing between interferometer arms.} \\
Detector quantum efficiency & 0.22\footnote{Fermionics $500~\rm{\mu m}$ photodiodes with specified QE of 95\%.} \\ 
\hline
System loss, $\eta_{sys}$  & 5.57 $\pm$ 0.2\footnote{Product of the above three terms. The uncertainty mostly comes from polarization dependent loss.} \\ \hline \hline 
Total loss, $\eta_{esc} \cdot \eta_{sys}$
& 6.88 $\pm$ 0.2 \\

\end{tabular}
\end{ruledtabular}
\end{table}

The fit returns $\eta_\mathrm{tot}=-6.73$~dB and an on-chip threshold $P_\mathrm{th}=52.2$~mW, in good agreement with individual measurements of these parameters. Phase noise, rather than the available parametric gain, limits the useful operating range. It produces the maximum amount of measured squeezing, beyond which the detected noise rises back above the shot-noise level. This same model allows us to infer the on-chip squeezing as a function of on-chip pump power --- that is the squeezing level that would be measured if all downstream losses were eliminated. The two bounding curves represent the range of achievable performance across devices on this chip. The upper bound (dashed line, $\eta_\mathrm{esc} = 76.6\%$) corresponds to the squeezer from which all squeezing data were collected. This device had a measured OPO threshold of 52~mW and was accessible within our available pump power budget. The lower bound (dotted line, $\eta_\mathrm{esc} = 97\%$) corresponds to the highest escape efficiency measured on the same chip, representing the best output coupling achievable with the current FPBG design. That device could not be characterized in the squeezing measurement because its higher OPO threshold exceeded our available on-chip pump power. 

Importantly, this power threshold can be substantially reduced by engineering the escape efficiency to be frequency-selective. Designing the front mirror to have a higher loaded Q at the pump frequencies than at the signal frequency $\omega_s$ allows efficient pump coupling into the cavity, without sacrificing the escape efficiency of the squeezed vacuum. Such wavelength-dependent mirror reflectivities are naturally accessible in the FPBG architecture through grating engineering, and represent a clear path toward simultaneously achieving lower threshold, higher $\eta_\mathrm{esc}$, and deeper on-chip squeezing in future device generations.


\textbf{Discussion: } This work shows for the first time that the low-loss FPBG architecture enables high intracavity nonlinear interaction and ensures the efficient out-coupling of the generated SMS light. The present squeezing level is mostly limited by the excess phase noise and the optical loss in the SV path.  In particular, the high efficiency of single-mode squeezed vacuum generation is suitable for continuous-variable (CV) quantum computing with the advantage of low-loss SiN photonic circuits~\cite{xanadu2025integrated}. The dispersion and stopband control also enable us to explore single-pump two-mode squeezing, of which the maximum gain can be set to the adjacent mode to the pump, supported by the narrow stopband. These are interesting for twin-beam sensing and other potential fundamental applications. With further escape-efficiency engineering, dispersion engineering, and on-chip filter integration, the FPBG microcavity holds promise as a portable and robust squeezed light source for quantum sensing and metrology applications.


\textbf{Acknowledgements: } We gratefully acknowledge funding from the DARPA INSPIRED program (HR0011-24-2-0360) and the support of the Maryland NanoCenter and its FabLab.    

\textbf{Data availability:} The data that support the plots within this paper and other findings of this study are available from the corresponding authors upon reasonable request.

\vspace{0.3cm}

\textbf{Methods} 

\textbf{Device Fabrication: } The FPBG cavities were fabricated in 300-nm-thick SiN with the advanced tapered grating (ATG) process detailed in Ref.~\cite{mario2025ol}. The layer stack comprises a 10-$\mu$m thermal SiO$_2$ bottom cladding, an LPCVD-deposited Si$_3$N$_4$ core, and a 3-$\mu$m PECVD SiO$_2$ top cladding. Device patterns were defined by 100-keV electron-beam lithography (Elionix ELS-G100) using a negative photoresist (maN-2400). After development, the SiN layer was etched by ICP fluorine chemistry. A 12-hour thermal anneal at 1050$^\circ$C was applied after top-cladding deposition to reduce residual N-H absorption and lower the propagation loss to 0.45~dB/m. The ATG sections at each mirror interface~\cite{mario2025ol} provide adiabatic mode conversion between the cavity waveguide mode and the Bragg Bloch mode, suppressing round-trip coupling loss that would otherwise limit the escape efficiency. The Bragg grating has a 5-$\mu$m mean waveguide width, 5-$\mu$m corrugation amplitude, and a 482-nm period, producing a 6.5-nm stopband centered at 1576.8~nm.

\begin{figure*}[h]
    \centering
    \includegraphics[width=\textwidth]{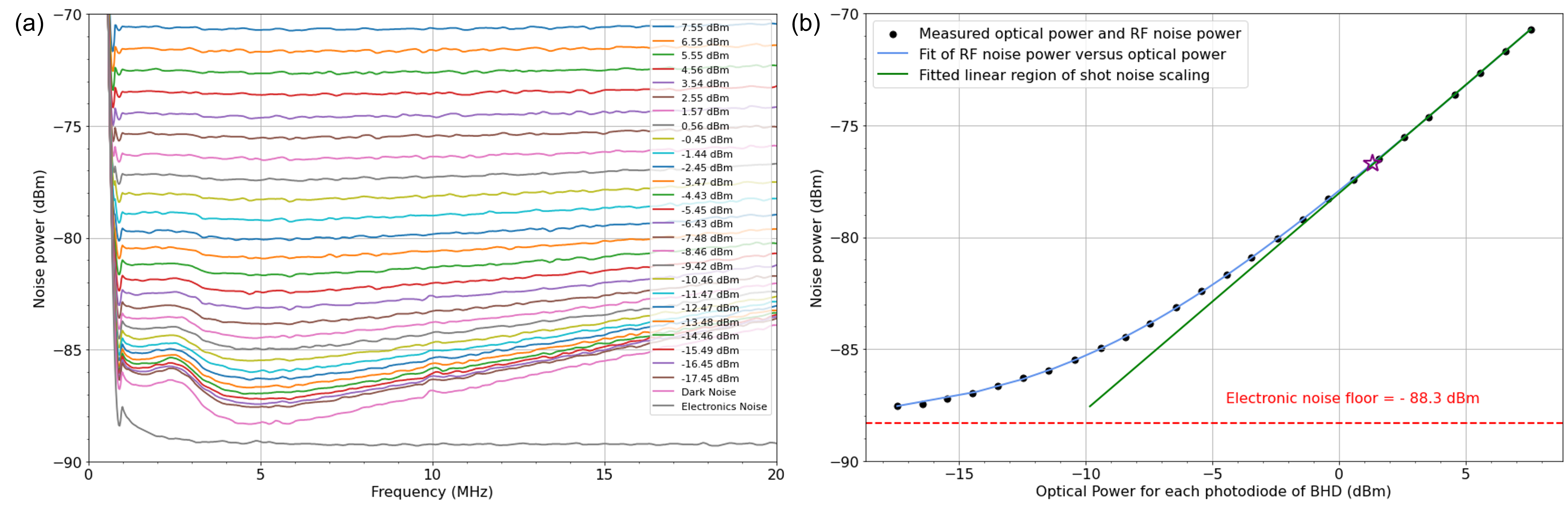} 
    \caption{\label{fig:shot noise} Verification of shot-noise limited regime for BHD.  (a) Full spectrum from 0-20 MHz detection frequency. The  legend shows the optical power for each photodiode (PD); (b) Zero span spectrum at 5 MHz offset frequency, characterizing shot noise power during squeezing measurements. The optical power is that provided by the LO on the balanced homodyne detector. The purple star represents the operating point during squeezing measurements, for which the optical power is 1.30 dBm for each photodiode. (a) and (b) were measured with an RFSA having 100 kHz RBW and 10 Hz VBW.}
\end{figure*}

\textbf{Shot Noise Calibration for BHD: } By varying the LO power and monitoring it with a 1\% port, we calibrated the shot noise scaling by varying the optical power on each detector with the same setup in Fig.~\ref{fig:setup}. We carefully choose optical power ranges from -17.45 dBm to 7.55 dBm, using 1 dB steps. The operating power is in the shot noise limited region, as shown in Fig.~\ref{fig:shot noise}.



\bibliography{apssamp_sqz}

@article{lawrie2019quantum,
  title={Quantum sensing with squeezed light},
  author={Lawrie, Benjamin J and Lett, Paul D and Marino, Alberto M and Pooser, Raphael C},
  journal={ACS Photonics},
  volume={6},
  number={6},
  pages={1307--1318},
  year={2019},
  publisher={ACS Publications}
}

@article{chen2014experimental,
  title={Experimental realization of multipartite entanglement of 60 modes of a quantum optical frequency comb},
  author={Chen, Moran and Menicucci, Nicolas C and Pfister, Olivier},
  journal={Physical Review Letters},
  volume={112},
  number={12},
  pages={120505},
  year={2014},
  publisher={APS}
}

@article{zhong2020quantum,
  title={Quantum computational advantage using photons},
  author={Zhong, Han-Sen and Wang, Hui and Deng, Yu-Hao and Chen, Ming-Cheng and Peng, Li-Chao and Luo, Yi-Han and Qin, Jian and Wu, Dian and Ding, Xing and Hu, Yi and others},
  journal={Science},
  volume={370},
  number={6523},
  pages={1460--1463},
  year={2020},
  publisher={American Association for the Advancement of Science}
}

@article{caves1981quantum,
  title={Quantum-mechanical noise in an interferometer},
  author={Caves, Carlton M},
  journal={Physical Review D},
  volume={23},
  number={8},
  pages={1693},
  year={1981},
  publisher={APS}
}

@article{vahlbruch2016detection,
  title={Detection of 15 dB squeezed states of light and their application for the absolute calibration of photoelectric quantum efficiency},
  author={Vahlbruch, Henning and Mehmet, Moritz and Danzmann, Karsten and Schnabel, Roman},
  journal={Physical Review Letters},
  volume={117},
  number={11},
  pages={110801},
  year={2016},
  publisher={APS}
}

@ARTICLE{Gaeta2020prl,
  title={Near-degenerate quadrature-squeezed vacuum generation on a silicon-nitride chip},
  author={Zhao, Yun and Okawachi, Yoshitomo and Jang, Jae K and Ji, Xingchen and Lipson, Michal and Gaeta, Alexander L},
  journal={Physical Review Letters},
  volume={124},
  number={19},
  pages={193601},
  year={2020},
  publisher={APS}
}

@article{Xanadu2021NatComm,
  title={Squeezed light from a nanophotonic molecule},
  author={Zhang, Y and Menotti, M and Tan, K and Vaidya, VD and Mahler, DH and Helt, LG and Zatti, L and Liscidini, M and Morrison, B and Vernon, Z},
  journal={Nature communications},
  volume={12},
  number={1},
  pages={2233},
  year={2021},
  publisher={Nature Publishing Group UK London}
}

@article{herr2025NatComm,
  title={Quadrature squeezing in a nanophotonic microresonator},
  author={Ulanov, Alexander E and Ruhnke, Bastian and Wildi, Thibault and Herr, Tobias},
  journal={Nature Communications},
  year={2025},
  publisher={Nature Publishing Group UK London}
}

@article{mario2020acs,
  title={On-chip {Fabry--P{\'e}rot Bragg grating} cavity enhanced four-wave mixing},
  author={Xie, Shengjie and Zhang, Yang and Hu, Yiwen and Veilleux, Sylvain and Dagenais, Mario},
  journal={ACS Photonics},
  volume={7},
  number={4},
  pages={1009--1015},
  year={2020},
  publisher={ACS Publications}
}

@article{mario2025ol,
  title={Over 100 million {Q} silicon nitride {Fabry--Perot Bragg} nanoresonators enabled by advanced tapered gratings},
  author={Zhang, Yang and Heidari Khouzani, Masoud and Yu, ChengDao and Veilleux, Sylvain and Dagenais, Mario},
  journal={Optics Letters},
  volume={50},
  number={23},
  pages={7348--7351},
  year={2025},
  publisher={Optica Publishing Group}
}

@article{taylor2016quantum,
  title={Quantum metrology and its application in biology},
  author={Taylor, Michael A and Bowen, Warwick P},
  journal={Physics Reports},
  volume={615},
  pages={1--59},
  year={2016},
  publisher={Elsevier}
}

@article{xanadu2025integrated,
  title={Integrated photonic source of {Gottesman--Kitaev--Preskill} qubits},
  author={Larsen, Mikkel V and Bourassa, J Eli and Kocsis, Sacha and Tasker, Joel F and Chadwick, Robert S and Gonz{\'a}lez-Arciniegas, Carlos and Hastrup, Jacob and Lopetegui-Gonz{\'a}lez, Carlos E and Miatto, Filippo M and Motamedi, A and others},
  journal={Nature},
  volume={642},
  number={8068},
  pages={587--591},
  year={2025},
  publisher={Nature Publishing Group UK London}
}

@article{LIGO2019quantum,
  title={Quantum-enhanced advanced LIGO detectors in the era of gravitational-wave astronomy},
  author={Tse, Maggie and Yu, Haocun and Kijbunchoo, Nutsinee and Fernandez-Galiana, A and Dupej, P and Barsotti, L and Blair, CD and Brown, DD and Dwyer, SE ea and Effler, A and others},
  journal={Physical Review Letters},
  volume={123},
  number={23},
  pages={231107},
  year={2019},
  publisher={APS}
}

@article{slusher1985observation,
  title={Observation of squeezed states generated by four-wave mixing in an optical cavity},
  author={Slusher, Richart E and Hollberg, LW and Yurke, Bernard and Mertz, JC and Valley, JF},
  journal={Physical Review Letters},
  volume={55},
  number={22},
  pages={2409},
  year={1985},
  publisher={APS}
}

@article{wu1986generation,
  title={Generation of squeezed states by parametric down conversion},
  author={Wu, Ling-An and Kimble, HJ and Hall, JL and Wu, Huifa},
  journal={Physical Review Letters},
  volume={57},
  number={20},
  pages={2520},
  year={1986},
  publisher={APS}
}

@article{Rajveer2022science,
  title={Few-cycle vacuum squeezing in nanophotonics},
  author={Nehra, Rajveer and Sekine, Ryoto and Ledezma, Luis and Guo, Qiushi and Gray, Robert M and Roy, Arkadev and Marandi, Alireza},
  journal={Science},
  volume={377},
  number={6612},
  pages={1333--1337},
  year={2022},
  publisher={American Association for the Advancement of Science}
}

@article{xuyi2021squeezed,
  title={A squeezed quantum microcomb on a chip},
  author={Yang, Zijiao and Jahanbozorgi, Mandana and Jeong, Dongin and Sun, Shuman and Pfister, Olivier and Lee, Hansuek and Yi, Xu},
  journal={Nature Communications},
  volume={12},
  number={1},
  pages={4781},
  year={2021},
  publisher={Nature Publishing Group UK London}
}

@article{lloyd1999cv,
  title={Quantum computation over continuous variables},
  author={Lloyd, Seth and Braunstein, Samuel L},
  journal={Physical Review Letters},
  volume={82},
  number={8},
  pages={1784},
  year={1999},
  publisher={APS}
}

@article{menicucci2006cvuniversal,
  title={Universal quantum computation with continuous-variable cluster states},
  author={Menicucci, Nicolas C and Van Loock, Peter and Gu, Mile and Weedbrook, Christian and Ralph, Timothy C and Nielsen, Michael A},
  journal={Physical Review Letters},
  volume={97},
  number={11},
  pages={110501},
  year={2006},
  publisher={APS}
}

@article{dutt2025highly,
  title={Highly squeezed nanophotonic quantum microcombs with broadband frequency tunability},
  author={Shen, Yichen and Hsieh, Ping-Yen and Srinivasan, Dhruv and Henry, Antoine and Moille, Gregory and Sridhar, Sashank Kaushik and Restelli, Alessandro and Chang, You-Chia and Srinivasan, Kartik and Smith, Thomas A and others},
  journal={arXiv preprint arXiv:2505.03734},
  year={2025}
}

@article{avik2015,
  title = {On-Chip Optical Squeezing},
  author = {Dutt, Avik and Luke, Kevin and Manipatruni, Sasikanth and Gaeta, Alexander L. and Nussenzveig, Paulo and Lipson, Michal},
  journal = {Phys. Rev. Appl.},
  volume = {3},
  issue = {4},
  pages = {044005},
  numpages = {7},
  year = {2015},
  month = {Apr},
  publisher = {American Physical Society},
  doi = {10.1103/PhysRevApplied.3.044005},
  url = {https://link.aps.org/doi/10.1103/PhysRevApplied.3.044005}
}

@article{PPLN2011efficient,
  title={Efficient homodyne measurement of picosecond squeezed pulses with pulse shaping technique},
  author={Eto, Yujiro and Koshio, Akane and Ohshiro, Akito and Sakurai, Junichi and Horie, Keiko and Hirano, Takuya and Sasaki, Masahide},
  journal={Optics Letters},
  volume={36},
  number={23},
  pages={4653--4655},
  year={2011},
  publisher={Optical Society of America}
}

@article{furst2011WGMniobate,
  title={Quantum light from a whispering-gallery-mode disk resonator},
  author={F{\"u}rst, JU and Strekalov, DV and Elser, D and Aiello, A and Andersen, Ulrik Lund and Marquardt, Ch and Leuchs, G},
  journal={Physical Review Letters},
  volume={106},
  number={11},
  pages={113901},
  year={2011},
  publisher={APS}
}

@article{mengjieyu202618,
  title={18-dB on-chip vacuum squeezing in an adaptively poled lithium niobate waveguide},
  author={Karnik, Tushar Sanjay and Ren, Xinyi and Lee, Chun-Ho and Wu, Bo-Han and Chaudhari, Mihir and Cheung, Clayton and Wang, James and Ma, Shi-Yuan and Mehrabad, Mahmoud Jalali and Christen, Ian and others},
  journal={arXiv preprint arXiv:2605.27607},
  year={2026}
}

@article{dean2026practical,
  title={Practical limits on integrated squeezers},
  author={Dean, Devin J and Park, Taewon and Madsen, Lars S and Terrason, Alex and Robison, Sam and Ahn, Geun Ho and Wang, Ziyu and Stokowski, Hubert S and Qi, Luke and Slim, Jesse J and others},
  journal={npj Nanophotonics},
  volume={3},
  number={1},
  pages={31},
  year={2026},
  publisher={Nature Publishing Group UK London}
}

@article{clark2026integratedCVquantum,
  title={Integrated photonics for continuous-variable quantum optics},
  author={Clark, Rachel N and Puzio, Bethany and Green, Oliver M and Pradyumna, Siva T and Trojak, Oliver and Politi, Alberto and Matthews, Jonathan CF},
  journal={Nature Photonics},
  pages={1--15},
  year={2026},
  publisher={Nature Publishing Group UK London}
}

@article{Sarpong:26,
author = {Shadrach K. Sarpong and Kinson Fang and Robson Nunes De Lima and Fatemehsadat Tabatabaei and Lance Shaffer and Andreas Beling and Steven M. Bowers},
journal = {CLEO 2026},
pages = {AW2D.1},
publisher = {Optica Publishing Group},
title = {Co-design of Low-Noise Optical Receivers for Quantum-limited Applications},
year = {2026},
url = {https://opg.optica.org/abstract.cfm?URI=CLEO_AT-2026-AW2D.1},
doi = {10.1364/CLEO_AT.2026.AW2D.1}
}

@article{Andreas2026heterogeneously,
  title={Heterogeneously integrated waveguide-coupled {InGaAs/InP SACM} avalanche photodiodes on silicon nitride for 1550 nm},
  author={Fatema, Tasneem and Xuan, Maxwell Wei and Singaraju, Prerana and Kim, Taegeon and Circir, Kubra and Guo, Xiangwen and Herrera, Daniel J and Campbell, Joe C and Dagenais, Mario and Beling, Andreas},
  journal={Optics Express},
  volume={34},
  number={5},
  pages={8787--8794},
  year={2026},
  publisher={Optica Publishing Group}
}

@article{Xanadu2020ScienceAdvances,
  title={Broadband quadrature-squeezed vacuum and nonclassical photon number correlations from a nanophotonic device},
  author={Vaidya, Varun D and Morrison, Blair and Helt, LG and Shahrokshahi, R and Mahler, Dylan H and Collins, Matthew J and Tan, K and Lavoie, Jonathan and Repingon, A and Menotti, M and others},
  journal={Science advances},
  volume={6},
  number={39},
  pages={eaba9186},
  year={2020},
  publisher={American Association for the Advancement of Science}
}

@article{Gaeta2019NatPho,
	title = {Photonic-chip-based frequency combs},
	volume = {13},
	issn = {1749-4893},
	url = {https://doi.org/10.1038/s41566-019-0358-x},
	doi = {10.1038/s41566-019-0358-x},
	number = {3},
	journal = {Nature Photonics},
	author = {Gaeta, Alexander L. and Lipson, Michal and Kippenberg, Tobias J.},
	month = mar,
	year = {2019},
	pages = {158--169},
}

@article{LN2023Science,
author = {Andreas Boes  and Lin Chang  and Carsten Langrock  and Mengjie Yu  and Mian Zhang  and Qiang Lin  and Marko Lončar  and Martin Fejer  and John Bowers  and Arnan Mitchell },
title = {Lithium niobate photonics: Unlocking the electromagnetic spectrum},
journal = {Science},
volume = {379},
number = {6627},
pages = {eabj4396},
year = {2023},
doi = {10.1126/science.abj4396}
}

@article{shekhar_roadmapping_2024,
	title = {Roadmapping the next generation of silicon photonics},
	volume = {15},
	issn = {2041-1723},
	url = {https://doi.org/10.1038/s41467-024-44750-0},
	doi = {10.1038/s41467-024-44750-0},
	number = {1},
	journal = {Nature Communications},
	author = {Shekhar, Sudip and Bogaerts, Wim and Chrostowski, Lukas and Bowers, John E. and Hochberg, Michael and Soref, Richard and Shastri, Bhavin J.},
	month = jan,
	year = {2024},
	pages = {751},
}

@article{wan_integrating_2026,
	title = {Integrating silicon photonics with complementary metal–oxide–semiconductor technologies},
	volume = {3},
	copyright = {2025 Springer Nature Limited},
	issn = {2948-1201},
	url = {https://www.nature.com/articles/s44287-025-00223-0},
	doi = {10.1038/s44287-025-00223-0},
	number = {1},
	urldate = {2026-04-12},
	journal = {Nature Reviews Electrical Engineering},
	publisher = {Nature Publishing Group},
	author = {Wan, Yating and He, William and Jaussi, James and Liao, Ling and Pan, David Z. and Bowers, John E. and Rong, Haisheng},
	month = jan,
	year = {2026},
	pages = {15--31},
}

@article{moody_2022_roadmap,
  title={2022 Roadmap on integrated quantum photonics},
  author={Moody, Galan and Sorger, Volker J and Blumenthal, Daniel J and Juodawlkis, Paul W and Loh, William and Sorace-Agaskar, Cheryl and Jones, Alex E and Balram, Krishna C and Matthews, Jonathan CF and Laing, Anthony and others},
  journal={Journal of Physics: Photonics},
  volume={4},
  number={1},
  pages={012501},
  year={2022},
  publisher={IOP Publishing}
}

@article{PsiQuantum_2025_Nature,
  title={A manufacturable platform for photonic quantum computing},
  journal={Nature},
  author = {PsiQuantum team},
  volume={641},
  number={8064},
  pages={876--883},
  year={2025},
  publisher={Nature Publishing Group UK London}
}

@article{zheshen2026squeezed,
  title={Squeezed-light generation in thin-film silicon nitride photonic integrated chips},
  author={Liu, Shuai and Hariri, Abdulkarim and Zhou, Kailu and Zhang, Yuheng and Hu, Deyuan and Reynolds, Nicholas and Zhang, Zheshen},
  journal={Advanced Photonics Nexus},
  volume={5},
  number={2},
  pages={026019},
  year={2026},
  publisher={SPIE}
}

@article{braunstein2005CVquantum,
  title={Quantum information with continuous variables},
  author={Braunstein, Samuel L and Van Loock, Peter},
  journal={Reviews of Modern Physics},
  volume={77},
  number={2},
  pages={513--577},
  year={2005},
  publisher={APS}
}

@article{polzik1992spectroscopy,
  title={Spectroscopy with squeezed light},
  author={Polzik, ES and Carri, J and Kimble, HJ},
  journal={Physical Review Letters},
  volume={68},
  number={20},
  pages={3020},
  year={1992},
  publisher={APS}
}

@article{Xu2026heterogeneously,
  title={Heterogeneously Integrated Squeezed-Light Generation and Detection on a Single Photonic Chip},
  author={Chen, Haoran and Westcott, Benjamin and Tabatabaei, Fatemehsadat and Guo, Xiangwen and Sun, Shuman and Yang, Zijiao and Koehler, Gedalia Y and Wang, Beichen and Sarpong, Shadrach and Bowers, Steven and others},
  journal={arXiv preprint arXiv:2608.13218},
  year={2026}
}

@article{Ferranti2026generation,
  title={Generation and detection of squeezed light on a single silicon photonic chip},
  author={Green, Oliver M and Puzio, Bethany and Hoggarth, Rowan A and Clark, Rachel N and Deacon, Edward CR and Clark, Alex S and Matthews, Jonathan CF and Ferranti, Giacomo},
  journal={arXiv preprint arXiv:2607.15461},
  year={2026}
}

@PREAMBLE{
 "\providecommand{\noopsort}[1]{}" 
 # "\providecommand{\singleletter}[1]{#1}%" 
}

\end{document}